# Cyber-Physical Resilience Planning of EV Fast Charging Feeders with Distributed BESS Adequacy under Control Latency and Readiness Requirements

Tien-Khai Nguyen, Trong-Nghia Le, *Member*, *IEEE*, Behnaz Papari, *Senior Member*, *IEEE*, Thi-Minh-Chau Le, Hoang-Minh-Vu Nguyen, and Viet-Anh Truong

***Abstract*—When fast charging load is large and network constrained, the time needed to restore trusted corrective control becomes a resource planning parameter. Until control is restored, a degraded charging command acts on the feeder as a demand deviation that installed resources must absorb, and those resources must then be replenished before the next event. Grid aware charging studies assume corrective flexibility is available, cyber resilience studies optimize detection, mitigation or control restoration and storage supported charging studies dispatch a resource of given size, so none sizes storage for this interval. A two stage robust planning model is formulated in which bounded control layer deviations, a finite corrective control latency and a post event readiness requirement determine site specific battery power and energy under feeder voltage, thermal and substation limits. Installed power stops responding to latency once the instantaneous support requirement is set, whereas installed energy accumulates with latency, and a planner that assumes instantaneous correction installs no storage and fails for every positive latency tested. A joint recovery certificate shows that the attainable readiness margin grows in proportion to the recovery window, giving minimum horizons of 60 and 75 min on the IEEE 33 and 69 bus feeders at nominal ratings. Across the tested branch rating perturbations, these recovery horizons decrease monotonically and exhibit a convex dependence on thermal headroom. A small set of critical branches explains the observed sensitivity when sufficient thermal headroom is retained elsewhere in the feeder. Planning, certificate, an independent replay of 16 constraint families and nonlinear AC power flow agree at the boundary.**

Manuscript submitted: 30 November 2026

This work was supported by Ho Chi Minh City University of Technology and Engineering (HCM-UTE), Hanoi University of Science and Technology (HUST), and University of Architecture Ho Chi Minh City (UAH), Vietnam.

*(Corresponding author: Trong-Nghia Le)*

Tien-Khai Nguyen, Trong-Nghia Le and Viet-Anh Truong are with the Department of Electrical and Electronics Engineering, Ho Chi Minh City University of Technology and Engineering, 01 Vo Van Ngan, Thu Duc ward, Ho Chi Minh City 71307, Vietnam (e-mail: 2430605@student.hcmute.edu.vn; trongnghia@hcmute.edu.vn; anhtv@hcmute.edu.vn).

Behnaz Papari is with the Department of Automotive Engineering and Electrical and Computer Engineering, Clemson University, Riggs Hall, 433 Calhoun Dr, Clemson, SC 29634, USA (e-mail: bpapari@clemson.edu).

Thi-Minh-Chau Le is with the School of Electrical and Electronic Engineering, Hanoi University of Science and Technology, 01 Dai Co Viet, Bach Mai ward, Ha Noi 11618, Vietnam (e-mail: chau.lethiminh@hust.edu.vn).

Hoang-Minh-Vu Nguyen is with the Department of Urban Infrastructure Engineering, University of Architecture Ho Chi Minh City, 196 Pasteur, Xuan Hoa Ward, Ho Chi Minh City 72421, Vietnam (email: vu.nguyenhoangminh@uah.edu.vn).

## I. INTRODUCTION

FAST charging is becoming spatially concentrated and remotely controllable at the same time, which places a large dispatchable load behind a communication and control chain. The physical demand seen by a distribution feeder therefore depends not only on driver behavior but also on whether the path issuing charging set-points is intact. If corrective commands cannot be issued for a finite interval, the affected chargers follow the degraded set-point and the feeder must satisfy its voltage, thermal and substation limits with resources that are already installed. Storage that appears adequate in normal operation, where charging can be curtailed or rescheduled on demand, can be inadequate exactly when curtailment is unavailable. The planning question is therefore how the time required to restore trusted corrective control translates into installed storage capability, and whether that capability can be recovered before the next event.

### *A. Literature Review and Research Gaps*

Grid-aware EV integration research has established that charging flexibility is valuable and must be exercised within network limits. System-level co-planning shows that smart unidirectional charging captures most of the cost benefit of flexibility while bidirectional charging earns its value mainly in balancing markets [1]. At distribution level, concentrated charging raises peak demand, voltage deviation and thermal loading [2], and megawatt-class charging introduces power allocation and storage coordination problems of its own [3]. Grid-aware scheduling dispatches charging stations within voltage and branch flow limits with experimental validation [4]. This stream answers how available flexibility should be scheduled and valued. It does not ask what must be installed when that flexibility cannot be commanded.

Storage has been treated mainly as an operating resource. Multiple storage equipped fast charging stations have been coordinated in real time [5], storage has been combined with renewables to manage peak, cost and emissions at ultra fast sites [6], aggregate EV flexibility has been characterized through power and energy boundaries for reserve provision [7], and distribution security has been embedded in aggregator

TABLE I
POSITIONING AGAINST RECENT LITERATURE

| Stream | Net. | Cyber | MW | MWh | Lat. | Ready |
|---|---|---|---|---|---|---|
| Grid-aware charging [1]–[4] | • | — | — | — | — | — |
| Storage operation [5]–[9] | • | — | ∘ | ∘ | — | — |
| EVCS security [10]–[13] | — | • | — | — | — | ∘ |
| LAA mitigation, recovery [15]–[20] | • | • | — | — | — | ∘ |
| Risk transfer [21] | • | • | — | — | — | — |
| This work | • | • | • | • | • | • |

Note: Net.: feeder constraints. MW, MWh: storage power and energy as planning decisions. Lat.: corrective control latency as a planning driver. Ready: post-event storage readiness. • addressed; ∘ partially (operating resource of given size, or cyber recovery of a control function rather than of stored energy).

offers that lease utility storage [8]. Reviews organize this literature around scheduling, pricing and market interaction [9]. In each case the decision is the operation of a resource whose capacity is given.

Cybersecurity research confirms that charging infrastructure is an attack surface. Charge manipulation attacks can alter aggregated demand and are detectable with unsupervised learning [10]; a systematic review of vehicle to grid security finds that protection dominates while recovery is comparatively underdeveloped [11]; intrusion detection [12] and operator based isolation of charging actuation attacks [13] identify compromised communication or actuation. Detection is necessary, but it neither removes the interval between the onset of degraded control and the restoration of trusted action nor produces an installed capacity.

The power system literature treats cyber and physical layers as interdependent [14]. Rare event sampling shows that load altering attacks can defeat conventionally secure grids [15]. Mitigation has advanced through distribution reconfiguration under strategic attacks [16], structure preserving control against dynamic attacks [17], cyber recovery that couples malware removal with system operation [18], impact assessment across coordinated transmission and distribution operation [19] and cybersecurity by design for voltage regulation [20]. The closest financial treatment hedges distribution operating cost against load manipulation through insurance, with storage dispatched rather than sized [21]. These contributions show that prevention, mitigation, control, reconfiguration, recovery and risk transfer are all viable. None of them sizes storage from the duration of lost control.

Read together, the streams answer different questions as shown in Table I. Available flexibility is not network deliverable flexibility, network deliverability is not finite duration adequacy, surviving an event is not being ready for the next one and restoring a control function is not restoring stored energy. What remains unresolved is the planning relation that converts corrective control restoration latency and post event readiness into feeder constrained, site specific storage power and energy. The present work also extends grid impact aware planning [22], where a charging layout is mapped back to bus injections and checked by AC power flow, by making storage an endogenous planning resource and by requiring feasibility over both the disturbance and the readiness recovery that follows.

### *B. Contributions*

1) *Cyber to physical adequacy formulation.* A two stage robust planning model translates corrective control latency and post event readiness into feeder constrained, site specific storage power and energy capacities and separates instantaneous support adequacy from duration adequacy (Sections II, III and V-B).
2) *Joint disturbance recovery feasibility.* Event discharge is coupled to post event recharge, charging backlog recovery and site level terminal readiness. A joint certificate that is equivalent to the fixed plan recourse problem locates the recovery limited regime and reveals that its margin grows in proportion to the recovery window (Sections III, IV and V-D).
3) *Network constrained characterization of adequacy and recovery.* Minimum recovery horizons of 60 and 75 min are obtained at 5 min resolution on the tested feeders, are unchanged under nonbinding capacity caps and coincide for fixed and globally reoptimized portfolios. Their dependence on branch ratings is shown to be confined to a critical set of conductors identified from a single planning solve, and the distinct event and recovery roles of thermal limits are quantified (Sections V-D to V-F).
4) *Independent multi layer validation.* A latency misestimation benchmark, an independent full precision replay that does not invoke the model builder and nonlinear AC power flow on the same trajectory complement the planning results (Sections V-B and V-G).

The remainder of this paper is organized as follows. Section II defines the framework, Section III the model and Section IV its analytical properties and validation design. Section V reports the case studies and Sections VI and VII discuss and conclude.

## II. CYBER-PHYSICAL PLANNING FRAMEWORK

### *A. Disturbance Representation*

A radial feeder hosts fast charging clusters $j \in \mathcal{J}$ with intended coincident demand $p_j^{ev0}$ and nameplate $\bar{P}_j^{cap}$, together with candidate storage sites $b \in B$. The intended build out is AC feasible in the absence of a disturbance. A bounded control layer deviation adds

$$\Delta p_j = m_j \rho \left( \bar{P}_j^{cap} - p_j^{ev0} \right), m_j \in \{0, 1\}, \sum_j m_j \leq \Gamma \tag{1}$$

so at most $\Gamma$ clusters deviate, each by a fraction $\rho$ of its unused headroom. Each admissible choice of $m$ is a scenario $\omega \in \Omega$. This represents the physical effect of degraded controllability, not the execution of an attack: no packet level behavior, exploit path or malware propagation is modeled and no detection capability is claimed. The abstraction is adequate because the planning answer depends on the magnitude, location and duration of the deviation rather than on its cause.

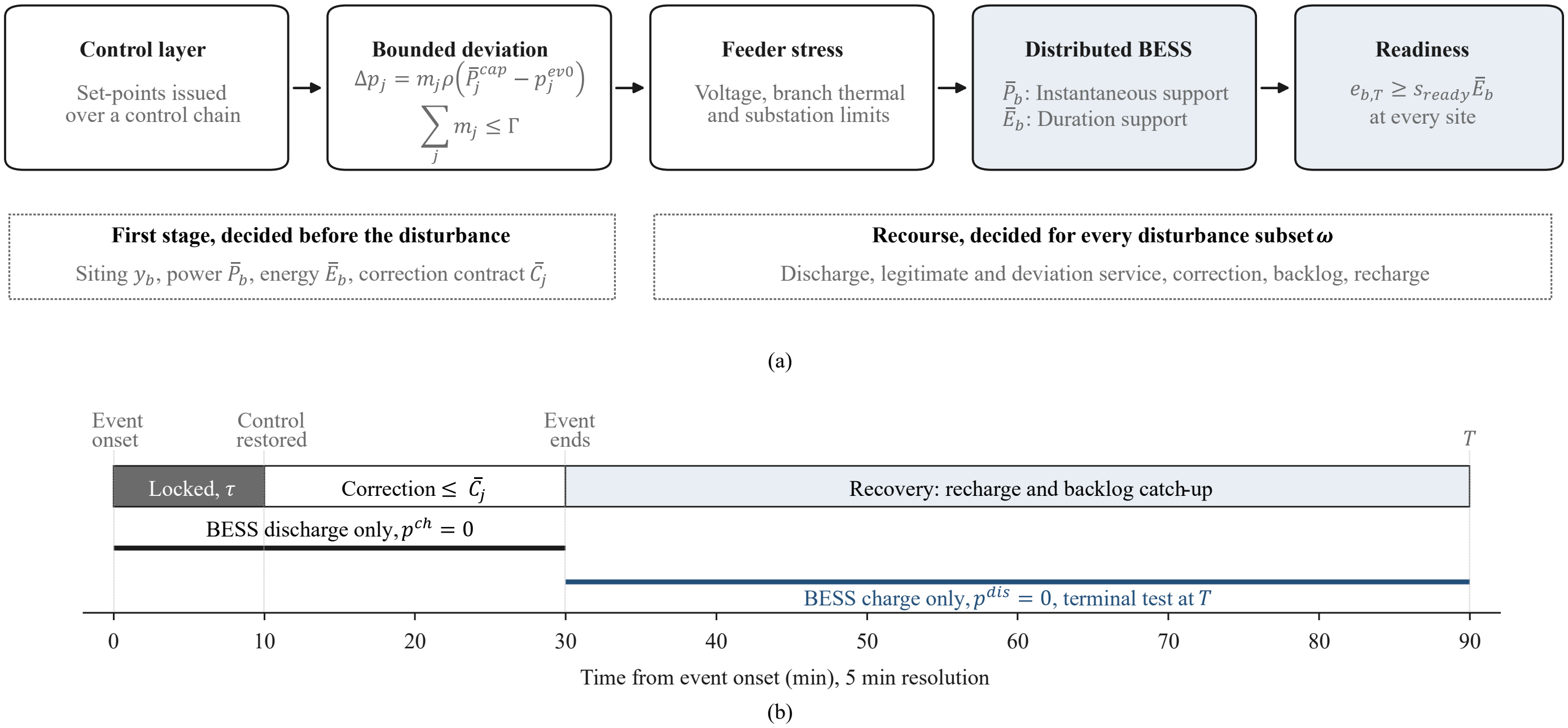

**Fig. 1.** (a) Adequacy chain from control layer degradation to site level readiness, with investment decided before the disturbance and recourse decided per scenario. (b) Timeline of the boundary study: locked latency, correction window, discharge only event window and charge only recovery window ending with the terminal readiness test.

### *B. Timing and Decisions*

The horizon $\mathcal{T}$ has an event window $[0, T_{ev})$ and a recovery window $[T_{ev}, T_{ev} + T_{rec})$ at resolution $\Delta t$ as shown in Fig. 1. During the first $\tau$ minutes the deviating clusters are uncontrollable, so neither contracted correction nor interruption of legitimate charging is admissible; after $\tau$, correction is available up to the contracted amount. First stage decisions are storage siting $y_b$, power $\bar{P}_b$, energy $\bar{E}_b$ and a correction contract $\bar{C}_j$, taken before $\omega$ is known. Recourse is taken per scenario and comprises discharge and charge, served legitimate and deviation related power, correction, deferred energy backlog and catch up charging. Curtailing the manipulated excess creates no obligation because no driver requested that energy, whereas curtailing legitimate demand creates a backlog that must be served later. This asymmetry is what couples the event to the recovery window.

## III. FEEDER CONSTRAINED BESS ADEQUACY MODEL

### *A. Storage Power and Energy*

For every $b$, $t$ and $\omega$,

$$\bar{P}_b \leq P^{\max} y_b, \bar{E}_b \leq E^{\max} y_b, y_b \in \{0,1\}, \tag{2}$$

$$0 \leq p_{bt\omega}^{dis}, p_{bt\omega}^{ch} \leq \bar{P}_b, 0 \leq e_{bt\omega} \leq \bar{E}_b, \tag{3}$$

$$e_{b,t+1,\omega} = e_{bt\omega} + \eta_c p_{bt\omega}^{ch} \Delta t - \frac{p_{bt\omega}^{dis} \Delta t}{\eta_d}, e_{b0\omega} = s_0 \bar{E}_b, \tag{4}$$

$$p_{bt\omega}^{dis} = 0 \; (t \geq T_{ev}), \qquad p_{bt\omega}^{ch} = 0 \; (t < T_{ev}), \tag{5}$$

$$e_{b,T,\omega} \geq s_{ready} \bar{E}_b. \tag{6}$$

Constraint (5) prevents an energy shortfall from being disguised as simultaneous charge and discharge, and (6) requires every site, not the aggregate, to be ready at the end of the horizon. Power and energy are separate adequacy dimensions because $\bar{P}_b$ bounds support at a single step while $\bar{E}_b$ bounds its time integral through (4).

### *B. Charging Service and Backlog*

With $s^{leg}$ and $s^{cy}$ the served legitimate and deviation related power, $c^{leg}$ curtailed legitimate power and $p^{rec}$ catch up power,

$$s_{jt\omega}^{leg} + c_{jt\omega}^{leg} = p_j^{ev0}, 0 \leq s_{jt\omega}^{cy} \leq \Delta p_j, t < T_{ev}, \tag{7}$$

$$s_{jt\omega}^{cy} = \Delta p_j, c_{jt\omega}^{leg} = 0, t < \tau, m_j = 1, \tag{8}$$

$$c_{jt\omega}^{leg} + \left( \Delta p_j - s_{jt\omega}^{cy} \right) \leq \bar{C}_j, t < T_{ev} \text{ except (8)}, \tag{9}$$

$$s_{jt\omega}^{leg} = p_j^{ev0} + p_{jt\omega}^{rec}, s_{jt\omega}^{cy} = 0, t \geq T_{ev} \; , \tag{10}$$

$$s_{jt\omega}^{leg} + s_{jt\omega}^{cy} \leq \bar{P}_j^{cap}, t \in \mathcal{T}, \tag{11}$$

$$d_{j,t+1,\omega} = d_{jt\omega} + \left( p_j^{ev0} - s_{jt\omega}^{leg} \right) \Delta t, \; d_{j,T,\omega} \leq \epsilon_d. \tag{12}$$

with $d_{j0\omega} = 0$, all variables nonnegative and $0 \leq \bar{C}_j \leq \bar{P}_j^{cap} - p_j^{ev0}$. Substituting (7) into (12) yields $d_{j,t+1,\omega} = d_{jt\omega} + c_{jt\omega}^{leg} \Delta t$ during the event, whereas substituting (10) yields $d_{j,t+1,\omega} = d_{jt\omega} - p_{jt\omega}^{rec} \Delta t$ during recovery. Thus, deferred legitimate charging accumulates during the event and is subsequently reduced by catch-up charging, subject to the charging capacity constraint (11). The catch-up power is already included in $s_{jt\omega}^{leg}$ and is therefore counted once. Clusters that do not deviate remain controllable throughout and may be corrected from $t = 0$. The bound $\epsilon_d = 10^{-4}$ MWh is a model acceptance limit on residual unserved energy rather than a solver tolerance. The independent verification procedure is described in Section IV-D, while numerical compliance with this bound is reported in Section V-G.

### *C. Feeder Network*

Each period uses the linearized branch flow model on the radial topology [25], [26]. With $P_{kt\omega}, Q_{kt\omega}$ the flows on the branch $k$ feeding bus $i$, $\mathcal{C}(i)$ its child branches and $v$ squared voltage,

$$P_{kt\omega} = \sum k' \in \mathcal{C}(i)\ P_{k't\omega} - p_{it\omega}^{inj}, \tag{13}$$

$$Q_{kt\omega} = \sum k' \in \mathcal{C}(i)\ Q_{k't\omega} - q_{it\omega}^{inj}, \tag{14}$$

$$v_{it\omega} = v_{\pi(i)t\omega} - 2(r_k P_{kt\omega} + x_k Q_{kt\omega}), \tag{15}$$

$$V_{\min}^2 \leq v_{it\omega} \leq V_{\max}^2, \tag{16}$$

Here, $p_{it\omega}^{inj}$ represents the net active power injection after accounting for base demand, served EV charging and BESS discharge minus charging. Similarly, $q_{it\omega}^{inj}$ accounts for base reactive demand and the reactive power associated with served EV charging at the specified cluster power factor. BESS operation is modeled at unity power factor. The slack-bus squared voltage is fixed at $V_{\text{slack}}^2$. Branch and substation apparent power limits are enforced through an inscribed octagon at margin $\mu = 0.99$ of the rating, which is conservative by construction. Ratings are synthetic operational limits equal to the base peak apparent flow of each branch scaled by $1 + h$ with $h = 0.6$; they are not measured ampacities, and their influence is quantified in Section V-E. Nonlinear AC power flow by backward forward sweep [27] is used only for independent verification.

### *D. Robust Formulation and Solution*

With $x = (y, \bar{P}, \bar{E}, \bar{C})$ and an annualized cost $c(x)$ that uses planning coefficients of 60 kUSD/MW-yr for storage power, 25 kUSD/MWh-yr for storage energy, 5 kUSD/yr per site and 8 kUSD/MW-yr for the correction contract, the problem is

$$\min_x c(x) \text{ s.t. } \forall \omega \in \Omega\ \exists\ u_\omega : \text{(2)-(16)} \tag{17}$$

Because $|\Omega|$ is small for practical $\Gamma$, every scenario is enumerated with its own recourse, which yields a mixed integer linear program solved by branch and cut without any cutting plane convergence argument. The quantifier order in (17) matters: recourse may differ across scenarios but investment may not. A second pass pins $x$ to the first pass optimum and minimizes legitimate curtailment and throughput, so the reported investment is not an arbitrary member of an optimal set. NREL cost components [29], [30] with a capital recovery factor of 0.0963 give 45.84 kUSD/MW-yr and 23.22 kUSD/MWh-yr instead. Re-solving the IEEE 33 latency sweep with these coefficients returns the same first stage siting, power, energy and correction contract at every latency and the same economic switching latency of 15 min, so no physical result depends on this choice; reported costs refer to the planning coefficients. For IEEE 33 the model has 17,132 variables and 53,924 constraints; for IEEE 69 at its boundary 54,851 and 185,099; every instance solves within 9.9 s.

## IV. ANALYTICAL PROPERTIES AND VALIDATION DESIGN

### *A. Conditional Adequacy Relations*

If site $b$ must sustain a support profile $p_b^{req}(t)$ over the uncontrollable interval, (3) and (4) give

$$\bar{P}_b \geq \max_{t<\tau} p_b^{req}(t), \bar{E}_b \geq \frac{1}{\eta_d s_0} \int_0^\tau p_b^{req}(t)dt \tag{18}$$

since only $s_0 \bar{E}_b$ is available at onset. These are conditional relations, not feeder imposed lower bounds derived independently of the optimization. When an optimum meets them with equality the corresponding constraint is active; this does not prove that the optimum is a physical minimum.

### *B. Joint Event Recovery Certificate*

For fixed $x$ and $\omega$, replace (6) by $e_{bT\omega} \geq \lambda s_{ready} \bar{E}_b$ for all $b$, keep every other event, correction, backlog, recovery and network constraint and maximize $\lambda$. If the original recourse is feasible, $\lambda = 1$ is attainable; if $\lambda^* \geq 1$, the maximizer satisfies (6) because $s_{ready} \bar{E}_b \geq 0$. Hence

$$\lambda^*(x, \omega) \geq 1 \Leftrightarrow \text{the recourse of } (x, \omega) \text{ is feasible.} \tag{19}$$

With $x$ fixed the certificate is a linear program. Its scope is one plan and one scenario; it says nothing about optimality of $x$ or about other plans, which is why fixed plan and globally reoptimized boundaries are reported separately. Since $e_{bT\omega} \leq \bar{E}_b$, $\lambda^* \leq 1/s_{ready}$.

### *C. Solver Pinned Optimal Face*

When a relaxation drives $\lambda^*$ to its ceiling $1/s_{ready}$, the optimal set is degenerate and a single optimal trajectory is one arbitrary member of it. Reading a mechanism from it is inadmissible. Instead $\lambda$ is fixed by equality to the solver returned $\lambda^*$ and auxiliary programs compute the attainable minimum and maximum of each aggregate quantity over that face, so conclusions rest on bounds that no alternative optimum can violate.

### *D. Independent Replay and AC Cross Check*

Validation has four layers: global planning feasibility, the certificate, an independent replay and nonlinear AC power flow on the same trajectory. The replay verifier neither imports nor calls the model builder; it rebuilds the topology and re-derives from the exported solver precision trajectory the SoC recursion, converter limits, event and recovery exclusivity, service and latency locking semantics, backlog recursion and its terminal bound, nodal injections, radial active and reactive balances against the exported flows, the voltage recursion against the exported voltages, the branch and substation octagons, voltage bounds, terminal readiness and the certificate margin. AC power flow is an independent feasibility check and is not claimed to prove the linearized model exact.

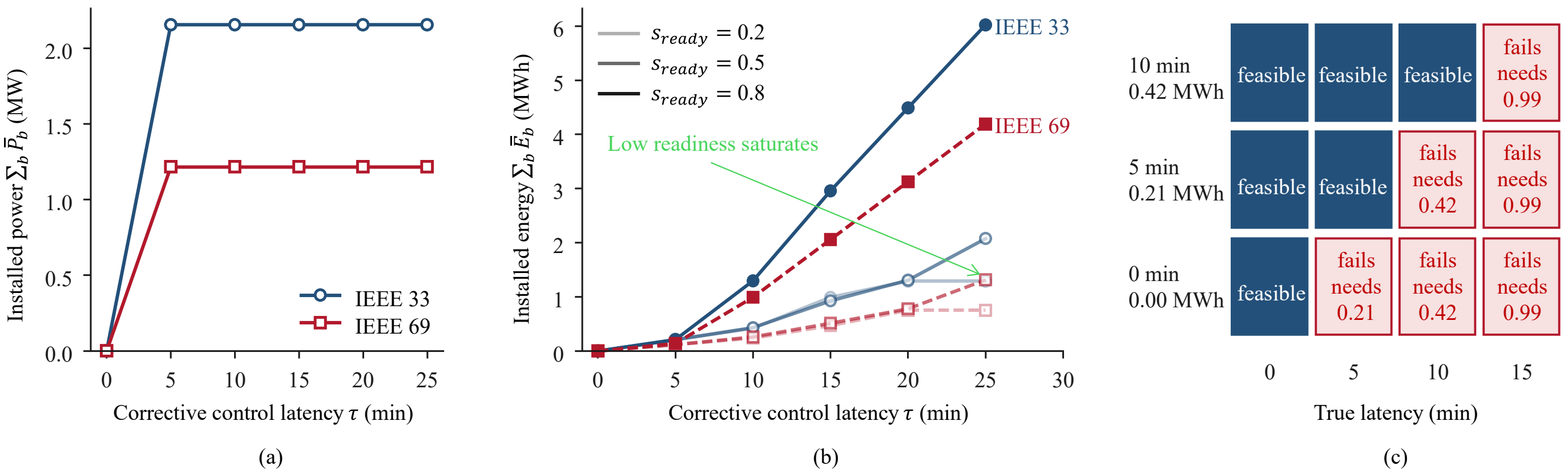

**Fig. 2.** (a) Installed power and (b) installed energy against corrective control latency at three readiness levels on both feeders. (c) Plans designed for an assumed latency, replayed with the first stage pinned under the true latency on IEEE 33 at $s_{ready} = 0.2$; failing cells report the energy required at the true latency.

## V. CASE STUDIES

### *A. Test Systems*

The IEEE 33 [23] and 69 [24] bus feeders in MATPOWER format [28] host a derived charging build out of four clusters at the ends of electrically long laterals, with candidate storage at each cluster. The resolution is 5 min, $T_{ev} = 30$ min, $\Gamma = 2$ and $\rho = 1$. The undisturbed EV charging build-out is selected to yield a minimum AC voltage of 0.95 p.u., corresponding to the lower boundary of ANSI C84.1 Range A. During both the event and recovery windows, the planning model enforces voltage limits of 0.90–1.05 p.u. (Range B), with the slack-bus voltage fixed at 1.05 p.u. Nonlinear AC validation adopts the same voltage limits with an acceptance tolerance of $10^{-3}$ p.u. Thus, a minimum voltage between 0.90 and 0.95 p.u. satisfies the operative planning limits while lying outside Range A. The charging and discharging efficiencies are $\eta_c = \eta_d = 0.95$, the initial SoC is $s_0 = 0.9$ and the per-site BESS capacity limits are 2.0 MW and 4.0 MWh. All scenario parameters are generated from one configuration under hash provenance.

### *B. Latency Separates Power from Energy Adequacy*

Once any uncontrollable interval exists, additional latency does not raise the peak support required at a single step, because the deviation is held and the binding network constraint recurs unchanged at every locked step. Installed power is therefore invariant beyond the first nonzero latency, at 2.156 MW on IEEE 33 and 1.216 MW on IEEE 69 as shown in Fig. 2a. Energy behaves differently because each further minute without correction adds an obligation that only stored energy can meet as shown in Fig. 2b. At low readiness the energy requirement saturates at 1.289 and 0.751 MWh once the correction contract has been abandoned, while at $s_{ready} = 0.8$ it keeps growing to 6.024 and 4.190 MWh. Readiness amplification is therefore regime dependent: the ratio of the two requirements is 1.00 at $\tau = 5$ min and 4.7 at $\tau = 25$ min on IEEE 33 (5.6 on IEEE 69).

At the boundary portfolio every site has the same energy to power duration of 11.7 min in Table II, which equals $\tau/(\eta_d s_0)$ and shows that (18) is active at each site individually rather than only in aggregate. Latency is thus priced in MWh and not in MW.

The consequence of ignoring this is shown by replaying plans designed for an assumed latency, with the first stage pinned, under the true latency in Fig. 2c. A planner that assumes instantaneous correction installs 0.00 MWh and is infeasible for every positive latency tested; at a true latency of 10 min it would have needed 0.42 MWh. More generally, a plan is feasible exactly when the true latency does not exceed the design latency, so latency is a planning input whose underestimation cannot be repaired in operation.

TABLE II
BOUNDARY PORTFOLIO AND ADEQUACY INDICATORS

| IEEE 33 site (bus) | $\bar{P}_b$ (MW) | $\bar{E}_b$ (MWh) | $\bar{E}_b / \bar{P}_b$ (min) |
|---|---|---|---|
| 18 | 0.523 | 0.102 | 11.7 |
| 22 | 0.523 | 0.102 | 11.7 |
| 25 | 0.409 | 0.080 | 11.7 |
| 33 | 0.702 | 0.137 | 11.7 |
| Indicator | IEEE 33 | IEEE 69 | |
| Power cap use, boundary | 0.351 | 0.228 | |
| Energy cap use, boundary | 0.034 | 0.022 | |
| Single site, least violation | 1.17 | 1.37 | |
| Switching latency across cost scenarios (min) | 5 to 25 | – | |

Note: The reported range covers the tested economic scenarios; the switching latency for the stated planning coefficients is 15 min.

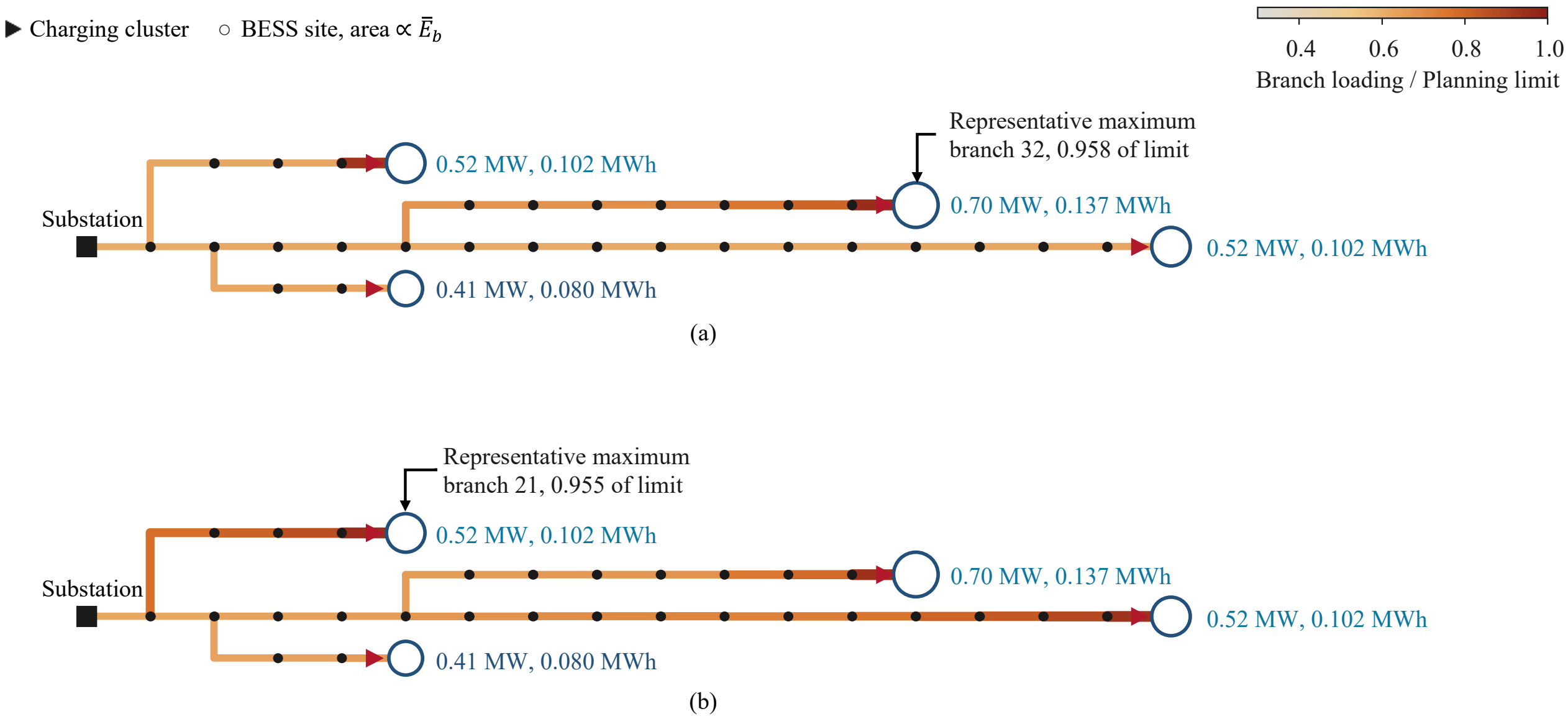

**Fig. 3.** IEEE 33 boundary case ($T_{rec}$ = 60 min, $s_{ready}$ = 0.9, worst scenario): sited storage and the maximum branch loading relative to the planning limit during (a) the event and (b) the recovery window. The branches carrying the representative maxima differ between the two stages.

### *C. Distributed Support*

An injection at a bus changes flows only on the path from that bus to the substation and leaves branches below it fixed by their own downstream demand, so a remote injection can raise voltage but cannot relieve a branch between it and a stressed lateral. Sweeping every non slack bus (32 and 68) over injections up to 50 MW under nonlinear AC, with a separate injection allowed for each scenario and adaptive refinement to $10^{-4}$ MW, no single site was feasible on either feeder; the least violating candidates, bus 33 and bus 27, still exceed their binding limits by 1.17 and 1.37 per unit of rating. The supported statement is conditional: no single storage location was found feasible under the tested AC model, disturbance envelope, candidate architecture and ratings. Fig. 3 shows the resulting portfolio together with the branch loading of the exact boundary trajectory.

### *D. Recovery Boundary*

The certificate evaluated on the reference portfolio reveals a simple structure in Fig. 4a. On both feeders $\lambda^*$ grows in proportion to the recovery window, with slopes 0.01724 and 0.01382 $min^{-1}$ and zero intercept to within $10^{-6}$, until it reaches the ceiling $1/s_{ready}$. Proportionality means that the state entering recovery is fixed and that the limiting site is replenished at a constant, network-limited rate, so the recovery-limited regime is a rate problem rather than an energy capacity problem. Interpolating the line places the crossing at 58.0 and 72.4 min; on the model's 5 min grid, IEEE 33 is infeasible at 55 min ($\lambda^* = 0.948$) and feasible at 60 min ($\lambda^* = 1.034$), and IEEE 69 is infeasible at 70 min ($\lambda^* = 0.967$) and feasible at 75 min ($\lambda^* = 1.036$).

Three checks make these boundaries properties of the planning problem rather than of a chosen portfolio or of a modelling artifact. First, the globally reoptimized problem with the first stage free changes classification at the same grid points on both feeders, so investment resizing does not buy recovery time here. Second, relaxing the per site caps to 100 MW and 500 MWh leaves classification, first stage solution and objective unchanged, and power cap utilization at the boundary is only 0.351 and 0.228. The longer window of Fig. 4c removes any need for additional energy, which is the same rate limitation seen from the capacity side.

### *E. Dependence on Branch Ratings*

Because the ratings are synthetic, the horizon must be examined as a function of them rather than reported as a constant. Scaling every rating by $m$ from 0.85 to 2.00 on IEEE 33 and from 0.90 to 1.30 on IEEE 69 moves the horizon monotonically and convexly in Fig. 4b; at $m = 0.9$ and $1.1$ the continuous crossing is 87.6 and 41.6 min on IEEE 33 and 109.2 and 52.3 min on IEEE 69. The horizon is therefore strongly rating dependent, and the question a reviewer must ask is which ratings. At every multiplier the certificate remains proportional to the recovery window (intercept below $10^{-5}$ after excluding points censored at the ceiling), and its continuous crossing lies inside the grid cell of the globally reoptimized boundary, so the rate limited structure and the agreement of fixed and global boundaries hold across the whole range rather than only at nominal ratings.

The answer is a small critical set. Let $S(\delta)$ contain the branches feeding the storage sites together with every branch whose loading in the exact boundary trajectory is within $\delta$ of its planning limit, so that it is obtained from one planning solve. For $\delta = 0.10$, $S$ contains the four site feeders on IEEE 33 (to buses 18, 22, 25, 33) and six branches on IEEE 69 (to buses 25, 26, 27, 46, 61, 65), where two branches just upstream of one site carry less than 10% slack. Scaling only $S$ by 0.9 or 1.1 reproduces the whole feeder result exactly on both feeders, whereas scaling only the remaining 28 and 62 branches by 0.9 or 1.1 leaves the horizons at 60 and 75 min, and so do independent random multipliers drawn from [0.9, 1.5] for every remaining branch in 8 of 8 and 6 of 6 draws. The criterion also marks its own limit: the most loaded remaining branch on IEEE 33 has a slack of about 12%, and derating the remainder by 15% moves the IEEE 33 horizon to 70 min, as predicted. The planning implication is that the horizon depends on the ratings of the conductors that serve the storage and charging sites, which the planner specifies in the first place, plus a slack check on the rest of the feeder; it does not depend on how the remaining synthetic ratings were constructed.

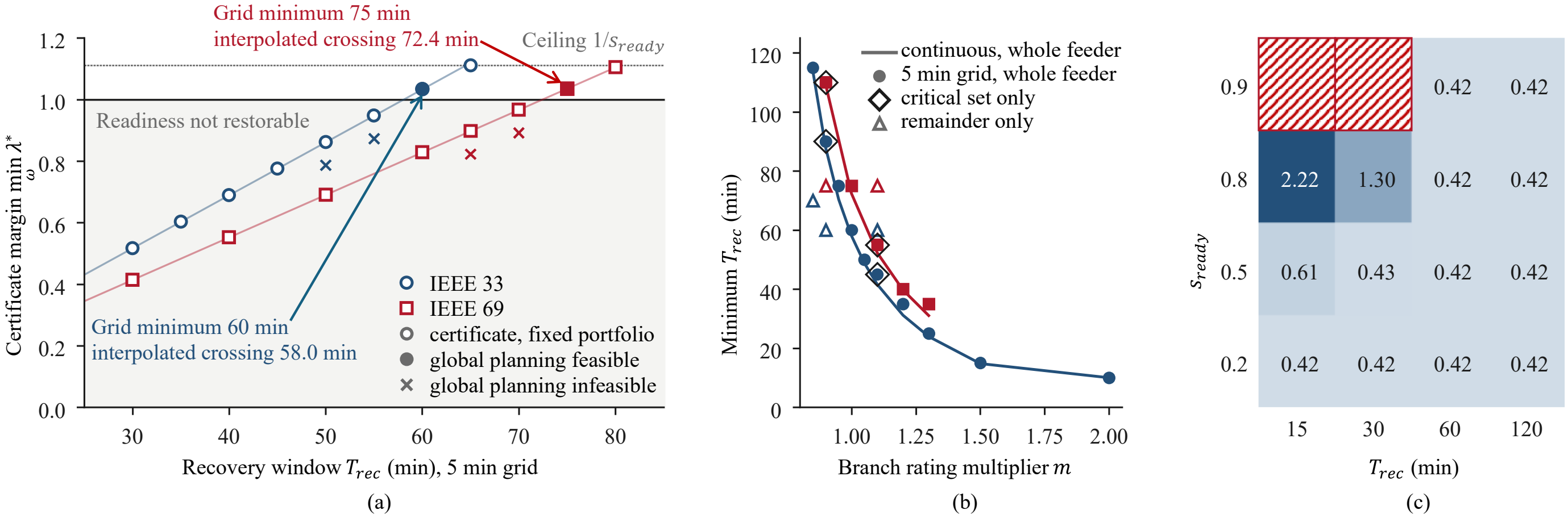

**Fig. 4.** (a) Certificate margin of the reference portfolio against the recovery window on both feeders, with global planning feasibility of the evaluated grid points; lines are fits through the origin. (b) Minimum recovery window against a rating multiplier $m$: continuous crossing and 5 min grid boundary for whole feeder scaling, with diamonds for scaling only the critical set and triangles for scaling only the remaining branches. (c) Installed energy required on IEEE 33 over recovery window and readiness; hatched cells indicate global planning infeasibility under the specified feeder model, candidate architecture and operating limits.

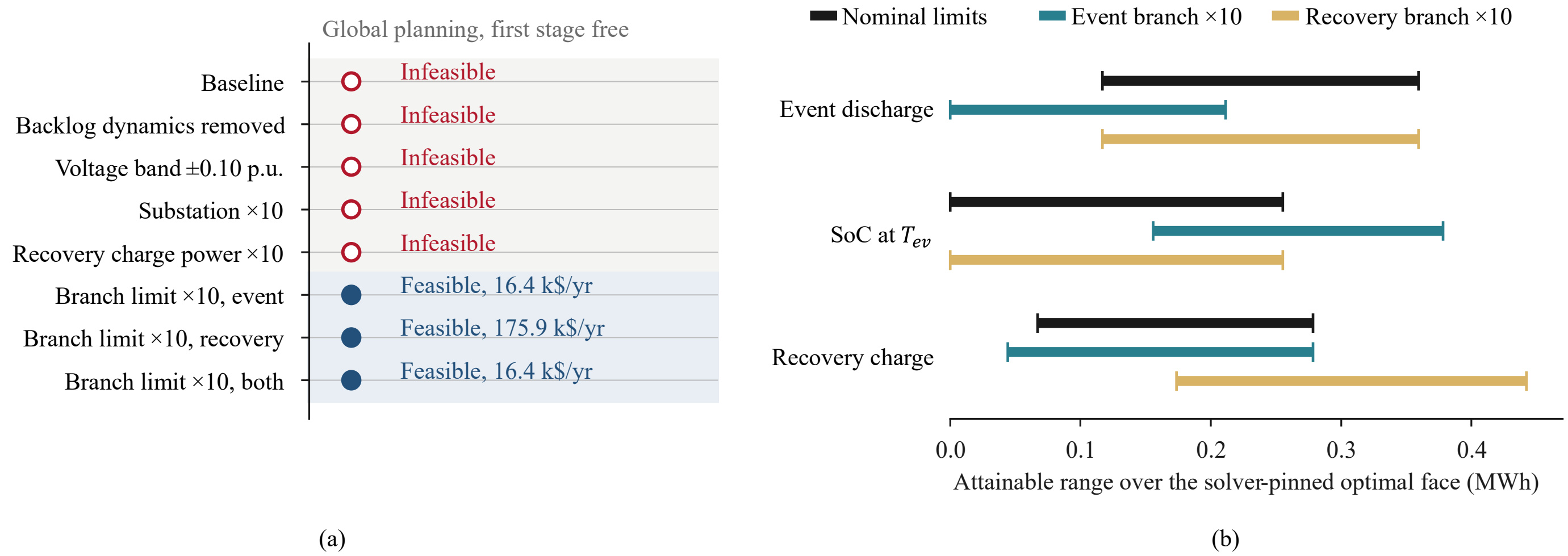

**Fig. 5.** Recovery-limited point of IEEE 33. (a) Global planning feasibility with the first stage free under single factor relaxations. (b) Attainable ranges of aggregate event discharge, event terminal SoC and recovery charge over the solver pinned optimal face of the reference portfolio.

### *F. Thermal Mechanism*

With the first stage free at the recovery limited point ($T_{rec} = 30$ min, $s_{ready} = 0.9$), among eight single factor relaxations only relaxation of branch limits restores global feasibility in Fig. 5a. Removing the backlog dynamics, widening the voltage band or scaling substation or recovery charging capacity tenfold leaves the problem infeasible; this does not show that those constraints never contribute, only that none of them alone separates feasible from infeasible here. Relaxing event stage limits alone yields 16.4 kUSD/yr, close to the no storage cost, whereas relaxing recovery stage limits alone yields 175.9 kUSD/yr, the full storage portfolio.

Both relaxations drive the certificate to its ceiling, so the mechanism is read from the solver pinned optimal face in Fig. 5b. Event stage relaxation tightens the attainable bounds on event support: the maximum event discharge falls from 0.359 to 0.211 MWh and the minimum SoC at the end of the event rises from 0.000 to 0.156 MWh. Recovery stage relaxation leaves the attainable ranges of event discharge and event terminal SoC numerically unchanged within solver tolerance and shifts the attainable recovery charge range from [0.067, 0.279] to [0.174, 0.442] MWh. Range invariance of two aggregates does not establish invariance of the full event trajectory, and no percentage magnitude is attributed. The bounds support a two role reading that the representative loading in Fig. 3 corroborates: event limits bound the burden carried into recovery, and recovery limits bound how quickly readiness is restored. In that trajectory the event maximum (0.958 of the limit) sits on the branch feeding bus 33 and the recovery maximum (0.955) on the branch feeding bus 22; this attribution is representative, not unique.

### *G. Validation*

At the IEEE 33 boundary ($T_{rec} = 60$ min, $s_{ready} = 0.9$), the global problem is feasible, $\min_{\omega} \lambda^* = 1.0343$, the independent replay passes all 16 families with a maximum equality residual of $5.0 \times 10^{-8}$ against solver exported flows and voltages in Table III and nonlinear AC power flow on the same trajectory converges at all 18 time steps without violating the adopted Range B voltage limits. The minimum AC voltage is 0.9377 p.u., whereas the linearized planning model predicts 0.9424 p.u. on the same trajectory. The difference of 0.0047 p.u. indicates that the linearized model overestimates the minimum voltage in this case. Therefore, voltage compliance is confirmed by nonlinear AC validation rather than inferred solely from the linearized planning solution. The terminal backlog reaches the model bound $\epsilon_d$ with zero violation of it. A separate AC assessment of 4794 operating points across latency, readiness, recovery, rating and cost cases found 0 hard violations; it does not contain this boundary case and is reported as broad robustness evidence.

TABLE III
INDEPENDENT REPLAY OF THE BOUNDARY TRAJECTORY

| Constraint family | Type | Max residual or violation |
|---|---|---|
| SoC recursion | Eq. | 6.3e-09 |
| SoC capacity | Ineq. | 0.0e+00 |
| Converter limits | Ineq. | 0.0e+00 |
| Event recovery exclusivity | Ineq. | 0.0e+00 |
| EV service balance | Eq. | 2.8e-17 |
| Backlog recursion | Eq. | 6.7e-10 |
| Terminal backlog | Ineq. | 0.0e+00 |
| Branch flow balance | Eq. | 4.8e-08 |
| Voltage recursion | Eq. | 5.0e-08 |
| Branch thermal octagon | Ineq. | 4.9e-09 |
| Substation octagon | Ineq. | 0.0e+00 |
| Voltage bounds | Ineq. | 0.0e+00 |
| Original terminal readiness | Ineq. | 0.0e+00 |
| Certificate terminal margin | Ineq. | 9.3e-10 |
| Cyber service semantics | Ineq. | 1.1e-16 |
| Non-negativity | Ineq. | 4.0e-17 |

Note: Tolerance $10^{-6}$; Terminal backlog is measured against the model bound $\epsilon_d = 10^{-4}$ MWh.

## VI. DISCUSSION

Latency enters this framework as an adequacy parameter rather than a control performance metric, and its effect is asymmetric across the two capacity dimensions. Instantaneous support is a spatial question settled by the worst binding constraint at one step, so it is fixed once any uncontrolled interval exists. Duration support is a temporal question whose answer accumulates, which is why the sized duration equals the latency scaled by $1/(\eta_d s_0)$. Treating storage capacity as one number hides this and can yield a portfolio that contains a deviation instantaneously but cannot sustain it. The benchmark makes the same point operationally: a latency assumption that is too optimistic cannot be corrected after installation.

Readiness extends feasibility beyond the disturbance. The proportional certificate shows that recovery is limited by the rate at which the feeder can deliver charging energy to the weakest site, and the rating sweep shows that this rate is governed by thermal headroom. Two planning levers follow: recovery time substitutes for installed energy in Fig. 4c, and thermal headroom substitutes for recovery time in Fig 4b. Restoring a compromised control function and restoring stored energy are therefore different processes with different constraints, and cyber recovery alone does not guarantee physical readiness.

The two feeders require different horizons, but they differ in topology, build out and synthetic ratings, and no experiment isolating topology was run; the difference is feeder dependent under the tested conditions. The absolute horizons are rating dependent, with the dominant sensitivity attributable to a critical set of conductors under the tested perturbations and sufficient remaining feeder headroom. The model is balanced and radial, ratings are synthetic operational limits, the deviation is a bounded abstraction of degraded controllability, latency is deterministic, planning uses a linear network model with nonlinear AC reserved for verification and the feeders are benchmarks rather than field systems. The contribution of the framework to a planner is a mapping from control restoration assumptions and readiness requirements to spatial storage power and energy, together with the few conductors whose ratings must be verified for that mapping to hold.

## VII. CONCLUSION

This work shows how finite corrective control restoration latency and post event readiness translate into feeder constrained, site specific storage power and energy. Power adequacy is set by instantaneous spatial support and stops responding to latency once any uncontrolled interval exists, whereas energy adequacy accumulates with latency and is amplified when a high readiness state must be restored. A planner that ignores latency installs nothing and fails. Recovery is limited by a network constrained replenishment rate, which yields a well defined minimum recovery horizon that is not an artifact of capacity caps or of the chosen portfolio but is governed by the ratings of a small, identifiable set of conductors serving the storage sites.

The framework lets a planner price control restoration time in physical units and size distributed storage against an explicit readiness requirement rather than against normal operating statistics. Natural extensions are a distribution of restoration times in place of a deterministic latency, unbalanced three phase feeders with measured ratings and sequences of events in which readiness is evaluated across a chain of disturbances. When charging demand is large and network constrained, the time required to restore trusted corrective control belongs in the resource adequacy calculation.